\documentclass[aps,prc,twocolumn,groupedaddress,nofootinbib]{revtex4-2}
\usepackage{graphicx}
\usepackage{dcolumn}
\usepackage{bm}
\usepackage{amsmath}
\usepackage{amsfonts}
\usepackage{hyperref}
\usepackage{cleveref}
\usepackage{xspace}
\usepackage[mathlines]{lineno}
\newcommand{\diff}{\ensuremath{\mathrm{d}}}
\newcommand{\LhThree}{\ensuremath{\mathrm{^3_\Lambda H}}\ifmmode\else\expandafter\xspace\fi}
\newcommand{\HeThree}{\ensuremath{{}^{3}\mathrm{He}}\ifmmode\else\expandafter\xspace\fi}
\newcommand{\HThree}{\ensuremath{{}^{3}\mathrm{H}}\ifmmode\else\expandafter\xspace\fi}

\begin{document}


\title{When Supernuclei Decay}

\author{Maximilian Mahlein}
\email[]{mahlein@hawaii.edu}
\affiliation{Department of Physics and Astronomy, University of Hawaii at Man\={o}a, 2505 Correa Rd, Honolulu, HI 96822}
\affiliation{TUM School of Natural Sciences, Physics Department, Technical University of Munich, James-Franck-Strasse 1, 85748 Garching b. M\"unchen}


\date{\today}

\begin{abstract}
This work makes predictions about the branching fractions of supernuclei - nuclei containing a charm baryon - into regular nuclei. It considers $A=2$ and $A=3$ supernuclei and \LhThree as a benchmark. Overall the conditional branching fractions $\mathcal{B}(\rightarrow d+\pi^++K^-)$ are below 5\%, while for $A=3$, $\mathcal{B}(\rightarrow\HeThree+\pi^++K^-)$ lie below 10\%, and depend strongly on the binding energy and baryonic content. Their values must be multiplied by the $\Lambda_c^+\rightarrow p+\pi^++K^-$ branching fraction, which can be modified by finite density effects, to obtain the absolute one. However, it appears to not depend on the shape of the $\Lambda_c^+N$ interaction potential. These values can be used to determine the yield of measured supernuclei in upcoming analyses by the ALICE and CBM experiments.
\end{abstract}


\maketitle

\section{Introduction}
Charmed nuclei, also known as supernuclei, are the bound state between ordinary and charmed Baryons, such as the $\Lambda_c^+$. They were first proposed in the 1970s, after the discovery of the first hypernucleus~\cite{DanyszPniewski1953} and the charm quark~\cite{JPsi1,JPsi2}. While many models predict supernuclei with large masses, the mass number of the lightest is very sensitive to the poorly understood $\Lambda_c^+N$ interaction. For $A=2$ ($\{\Lambda_c^+N\}$) most theoretical calculations predict no bound state, while some predict an $A=3$ bound state. Recent extrapolation of HAL QCD calculations to physical masses~\cite{Haidenbauer:2017dua} expect the first bound state to appear with $A=4$. The ALICE 3 Letter of Intent~\cite{ALICELOI} made estimates on the sensitivity to supernuclei in the $\{\Lambda_c^+ n\}\rightarrow d+\pi^++K^-$ and $\{\Lambda_c^+ nn\}\rightarrow \HThree+\pi^++K^-$ channels using a very simple branching fraction estimate of $3-10\%$, obtained by a momentum cut on the proton produced from a free $\Lambda_c^+\rightarrow p+\pi^++K^-$ decay. A recent statistical hadronization model calculation~\cite{Chimruang:2026jqe} estimated that $A=3$ and $A=4$ supernuclei will lie well in reach of ALICE and the upcoming CBM experiment, but they only estimated the corrected yields. In order to obtain the siginificance of a potential discovery, as well as the corrected experimental yields, the branching fraction needs to be known. In this work the exclusive branching fractions are calculated, using few-body nuclear wave functions including their dependence on binding energy and spin. The calculation is benchmarked using the only known $A=3$ hypernucleus \LhThree. Throughout this work the following nomenclature will be used: each nucleus will be described by its Baryon content, spin and isospin e.g. \LhThree=$\{\Lambda pn\}_{S=1/2}^{I=0}$.
\section{Calculation of Branching Fractions}
\label{sec:BRCalc}
In Quantum mechanics, the transition probability $\mathcal{P}$ from one state to another can be calculated by the square of the overlap of the initial state with the final state wave function
\begin{equation}
    \mathcal{P}=|\langle\psi_\mathrm{i}|\phi_\mathrm{f}\rangle|^2.
    \label{eq:OverlapIntegral1}
\end{equation}
Describing the decay of (hyper)nuclei into other nuclei in this way requires the treatment of the decay ($\Lambda\rightarrow p+\pi^-$) in terms of kinematics and spin polarization. For a two-body decay, the kinematics and spin polarization are fixed and a successful calculation of branching fractions $^3_\Lambda \mathrm{H}\rightarrow \mathrm{^3He}+\pi^-$ was already performed by Dalitz~\cite{Dalitz:1958zz} by directly calculating the overlap integral between the $\Lambda$ in the hypernucleus and the $p$ in the final state nucleus. When considering the decays of more massive particles, decays can become more complicated, such as in the case of the $\Lambda_c^+\rightarrow p + K^- + \pi^+$. In a 3-body decay, the kinematics is not fixed, and the evaluation of momentum and spin polarization depends on the exact kinematic configuration of the final state. For such states, a Monte Carlo approach is useful. It allows for a fully dynamic description of the multi-body decay process. For this, we use the coalescence technique employed in nuclei formation studies~\cite{Scheibl:1998tk,Bellini:2018epz,Blum:2019suo,Kachelrie2020,Mahlein2023}. For simplicity, let us consider the $A=2$ case. When expanding Eq.~\ref{eq:OverlapIntegral1} and introducing density matrices $\rho(x,x')$ one obtains
\begin{multline}
    \mathcal{P}=|\langle\psi_\mathrm{i}|\phi_\mathrm{f}\rangle|^2=\int \diff^3x\diff^3x'\psi^*_\mathrm{i}(x)\psi_\mathrm{i}(x')\phi_\mathrm{f}(x)\phi_\mathrm{f}^*(x')\\=\int\diff^3x\diff^3x'\rho_\mathrm{i}(x,x')\rho_\mathrm{f}(x,x').
\end{multline}
Introducing a coordinate transform to eliminate primed coordinates $r=(x+x')/2$, $\xi=x-x'$, as well as Wigner functions gives
\begin{equation}
    \rho_\mathrm{i}\left(r+\frac{\xi}{2},r-\frac{\xi}{2}\right)=\int \frac{\diff^3q}{(2\pi)^3} e^{-i q\cdot \xi} W_\mathrm{i}(r,q).
\end{equation}
And one arrives at
\begin{multline}
    \mathcal{P}=\int \diff^3r\diff^3qW_\mathrm{i}(r,q)\underbrace{\int\diff^3\xi e^{iq\cdot \xi}\rho_\mathrm{f}\left(r+\frac{\xi}{2},r-\frac{\xi}{2}\right)}_{=W_\mathrm{f}(r,q)}\\=\int \diff^3r\diff^3qW_\mathrm{i}(r,q)W_\mathrm{f}(r,q).
    \label{eq:OverlapIntegral2}
\end{multline}
The Wigner function takes the role of the classical phase space in quantum mechanics, so Eq.~\ref{eq:OverlapIntegral2} is a classical phase space overlap integral. $W_\mathrm{i}(r,q)$ contains the phase space of the initial remnant nucleus and the hyperon decay product. In the case of $_\Lambda^3\mathrm{H}$, those are a deuteron, a proton, and a pion. Ignoring the pion, we can find the probability of the three nucleons forming a $\mathrm{^3He}$ nucleus as the value of $W_\mathrm{^3He}(x_\mathrm{p},x_\mathrm{n}, x_\mathrm{p'},k_\mathrm{p},k_\mathrm{n},k_\mathrm{p'})$ at the phase-space element occupied by the triplet. Due to the nature of Wigner functions, this "Probability" can reach above 1 and below 0\footnote{The Wigner function of a N-body system is limited by $\pm8^{N-1}$. We use the normalization condition $\int\frac{d\Gamma\ W(\Gamma)}{(2\pi)^{3(N-1)}}=1$} and should be considered a weight, rather than a probability. Repeating this process many times effectively solves Eq.~\ref{eq:OverlapIntegral2} via Monte Carlo integration. In practice, the workflow for the concrete example of $\LhThree$ is as follows:

\begin{enumerate}
    \item Draw a $pn\Lambda$ phase space configuration 
    \item Decay $\Lambda\rightarrow p+\pi^-$ using \texttt{ROOT::TGenPhaseSpace} or Polarimetry (for $\Lambda_c^+ \rightarrow p+\pi^++K^-$, see below)
    \item Look up the value of $W_\mathrm{^3He}(x_\mathrm{p},x_\mathrm{n},x_\mathrm{p'},k_\mathrm{p} ,k_\mathrm{n},k_\mathrm{p'})$ with $p'$ the proton from the decay
\end{enumerate}
Using a flat sampling method over the initial phase space, the final Branching fraction can be expressed as
\begin{equation}
    \mathcal{B}(\LhThree\rightarrow \HeThree+\pi^-)=\frac{3}{2}\frac{\sum_i^N \mathcal{S}_i W_\mathrm{^3He}(p_i,n_i,p_i')W_\LhThree(p_i,n_i,\Lambda_i)}{\sum_i^N W_\LhThree(p_i,n_i,\Lambda_i)}
\end{equation}
The prefactor $3\over2$ accounts for the antisymmetrization of the two protons~\cite{Dalitz1959}. $\mathcal{S}_i$ represents the Spin-Isospin weight, which depends on the decay type, kinematics, and target nucleus. In the case of $\Lambda$, the PDG convention is used with a decay parameter of $\gamma_-=0.66$~\cite{PDG2026}. With an assumed \LhThree spin of $1/2$, a $S=1$ deuteron core and an antiparallel $\Lambda$ spectator, the average polarization of the proton after the decay is $\langle\textbf{P}_p\rangle=\frac{1+2\gamma_-}{3}\textbf{P}_\Lambda=C_{\Lambda\rightarrow p}\textbf{P}_\Lambda$. All polarizations are defined in the direction of the spin of the original $\Lambda_{(c)}$. We assign a weight of $w_s=\frac{1+2C_{\Lambda\rightarrow p}}{3}$. For isospin, since the deuteron core is $I=0$, coupling it to the decay proton gives $I=1/2$ with a unit Clebsch-Gordan coefficient, as required for \HeThree, so $S=w_s$. For charmed nuclei, the latest polarized phase space measurement from LHCb~\cite{LHCb:2023crj} is used together with the provided Polarimetry model~\cite{deBoer2026Polarimetry}. It provides full phase-space and polarization information for the proton from the $\Lambda_c$ decay. For each event, the proton 4-momentum $P_p'$ and polarization $C_{\Lambda_c^+\rightarrow p}$, as well as the pion 4-momentum, are extracted. The latter is important since the decay contains different topologies that lead to the same final state. Concretely, it can be a non-resonant decay, one with a $p+\bar{K}_0^*$ intermediate state, one with a $\Lambda+\pi^+$ intermediate state, and one with a $\Delta^{++}K^-$ intermediate state. For the latter, the proton is moved $\approx 1.3$ fm away from the original decay point, modeled using an exponential decay. This is done for 48.1\% of protons, which have a $\pi^+$ with an invariant mass of $1.3\leq m^2_{\pi^+p}\leq1.8$ $\mathrm{GeV}^2/c^4$. The fraction is tuned to reproduce the relative branching fraction $\Gamma_{\Delta^{++}K^-}/\Gamma_{p\pi^+K^-}=0.283$ in this channel. However, this channel is dominated by high-momentum final-state protons, which rarely form \HeThree in the first place. So removing this criterion does not change the final calculations within their uncertainties. The spin weight is again computed using $w_s=\frac{1+2C_{\Lambda^+_c\rightarrow p}}{3}$. The isospin weights $w_I$ are given in Tab.~\ref{tab:IsospinWeights}. For the $I=0$ states, the weight is always unity, similar to \LhThree. For $A=2$ supernuclei, the spin weight is $w_S=0.75+0.25C_{\Lambda_c^+\rightarrow p}$ evaluated in the original spin direction of the $\Lambda_c^+$.
The $A=3$ decay $(\rightarrow d+p+X)$ is treated by handling both $pn$ pairs separately, $d_1(pn)=\frac{\sum_i \mathcal{S}_i W_\mathrm{d}(p_i,n_i)W_\LhThree(p_i,n_i,\Lambda_i)}{\sum_i W_\LhThree(p_i,n_i,\Lambda_i)}$ and $d_2(p'n)=\frac{\sum_i \mathcal{S}_i W_\mathrm{d}(p'_i,n_i)W_\LhThree(p_i,n_i,\Lambda_i)}{\sum_i W_\LhThree(p_i,n_i,\Lambda_i)}$. The final branching ratio is then calculated as the coherent sum
\begin{equation}
    \mathcal{B}(\LhThree\rightarrow d+p+X)=(d_1+d_2-d_1d_2)(1-\mathcal{B}(\LhThree\rightarrow \HeThree\pi^-X)),
\end{equation}
adding both deuteron possibilities and removing the double-counted ones. The two deuteron contributions are combined only on the probability level, neglecting quantum mechanical interference caused by proton exchange. A further discussion on interference is given in App.~\ref{App:Interference}.
Furthermore, the \HeThree contribution is removed to ensure $\mathcal{B}(\LhThree\rightarrow d+p+\pi^-)+\mathcal{B}(\LhThree\rightarrow \HeThree+\pi^-)\leq 1$. Here, the assumption is that \HeThree formation takes precedent over $d$ formation, since most triplets forming a \HeThree will most likely also form at least one $d$.
The four-body decay $\mathcal{B}(\LhThree\rightarrow p+p+n+\pi^-)=1-\mathcal{B}(\LhThree\rightarrow \HeThree+\pi^-)-\mathcal{B}(\LhThree\rightarrow d+p+\pi^-)$.
\begin{table}[!hbt]
    \centering
    \begin{tabular}{r||c|c|c}
        $w_I$ weights & \HeThree/\HThree & $d_\mathrm{core}$ & $d_\mathrm{halo}$ \\\hline\hline
        $\{\Lambda_c^+n\}_{I=1/2}^{S=0}$        & ---  & 1/2  &  --- \\\hline
        $\{\Lambda_c^+n\}_{I=1/2}^{S=1}$        & ---  & 1/2  &  --- \\\hline
        $\mathrm{^3_\Lambda H}_{S=1/2}^{I=0}$   & 1  & 1  & 1/2  \\\hline
        $\{\Lambda_c^+ pn\}_{S=1/2}^{I=0}$      & 1  & 1  & 1/2  \\\hline
        $\{\Lambda_c^+ pn\}_{S=3/2}^{I=0}$      & 1  & 1  & 1/2  \\\hline
        $\{\Lambda_c^+ pn\}_{S=1/2}^{I=1}$      & 1/3  & 0  & 1/2  \\\hline
        $\{\Lambda_c^+ pp\}_{S=1/2}^{I=1}$      & 2/3  & ---  & 1/2  \\\hline
        $\{\Lambda_c^+ nn\}_{S=1/2}^{I=1}$      & 2/3  & ---  & 1/2  \\
    \end{tabular}
    \caption{The Isospin weights $w_I$ used in the calculations. $d_\mathrm{core}$ denotes the deuteron, which can be formed from the initial nucleon, and $d_\mathrm{halo}$ denotes the one from the nucleon stemming from the decay with one of the halo nucleons. In the case of $\{\Lambda_c^+ nn\}$ and $\{\Lambda_c^+ nn\}$, the core clearly cannot form a deuteron, but both possible halo deuterons carry the same weight.}
    \label{tab:IsospinWeights}
\end{table}

\section{Interaction Potentials and Wavefunctions}
\label{sec:Potentials}
For the $A=2$ and $A=3$ nuclei wave functions, three potentials are required: nucleon-nucleon, nucleon-$\Lambda$, and nucleon-$\Lambda_c^+$. The first is implemented with the Minnesota potential~\cite{MinnesotaPotential} with exchange parameter $u=1$ 
\begin{align}
    V_c(r)&= V_R(r) + \frac{3V_t(r) + V_s(r)}{4}\\
    V_\sigma(r)&= \frac{V_t(r) - V_s(r)}{4}.
\end{align}
The radial functions are $V_i(r)=V_{0i}\exp(-\kappa_ir^2)$, the parameters are in Tab.~\ref{tab:PotentialParameters}.
It is a central potential $V_c(r)$ with a spin-spin coupling term $V_\sigma(r)$ that is able to reproduce the \HeThree binding energy without requiring a 3-body force (See Tab.~\ref{tab:A3BranchingRatios}). The nucleon-$\Lambda$ interaction is modeled using a similarly constructed potential without the $V_R(r)$ term. It is taken from~\cite{Garrido:2024pwi} and adjusted to reach a binding energy of $E_B=2.38$~MeV in line with the world average $\Lambda$ removal energy\footnote{The Minnesota potential predicts a p-n binding energy of 2.202 MeV} of $B_\Lambda=0.176$~MeV. The nucleon-$\Lambda_c^{+}$ interaction is also a Gaussian potential taken from~\cite{Maeda2015}. It takes the form (ignoring spin operators)
\begin{align}
    \label{eq:MaedaPotential}
    V_c(r)&=V_r^1\exp(-\kappa_1r^2)+V_r^2\exp(-\kappa_2r^2),\\
    V_\sigma(r)&=V_s^1\exp(-\kappa_1r^2)+V_s^2\exp(-\kappa_2r^2).
\end{align}

\begin{table}[!hbt]
    \centering
    \begin{tabular}{c||c|c}
       NN  & $V_{0,i}$ (MeV) & $\kappa_i$ (fm$^{-2}$)\\
       \hline\hline
        $V_R$ & 200 & 1.487 \\\hline
        $V_t$ & -178 & 0.639 \\\hline
        $V_s$ & -91.85 & 0.465 \\
    \end{tabular}
    \hspace{1em}
    \begin{tabular}{c||c|c}
       N-$\Lambda$  & $V_{0,i}$ (MeV) & $\kappa_i$ (fm$^{-2}$)\\
       \hline\hline
        $V_R$ & --- & --- \\\hline
        $V_t$ & -30.914 & 0.529 \\\hline
        $V_s$ & -20.450 & 0.452 \\
    \end{tabular}
    \hspace{1em}
    \begin{tabular}{c||c|c}
       N-$\Lambda_c^+$  & $V_{0,i}$ (MeV) & $\kappa_i$ (fm$^{-2}$)\\
       \hline\hline
        $V_r^1$ & -149.25 & 1.235 \\\hline
        $V_s^1$ & 0.25 & 1.235 \\\hline
        $V_r^2$ & 101.125 & 4.0 \\\hline
        $V_s^2$ & -2.625 & 4.0 \\
    \end{tabular}
    \caption{Potential parameters used for the Gaussian potentials. The NN potential is the Minnesota potential~\cite{MinnesotaPotential}, and the N-$\Lambda$ potential is adapted from~\cite{Garrido:2024pwi}. The N-$\Lambda_c^+$ potential is taken from~\cite{Maeda2015}.}
    \label{tab:PotentialParameters}
\end{table}

These potentials are used to calculate the bound-state wave functions. For $A=2$, no hypernucleus exists, but the chosen potential predicts two supernuclei, the deuteron-like $\{\Lambda_c^+n\}_{I=1/2}^{S=1}$ and $\{\Lambda_c^+n\}_{I=1/2}^{S=0}$. The binding energies are shown in Tab.~\ref{tab:cDeuteronBranchingRatio}. They are calculated using an independent bound-state solver but agree with those published in Ref.~\cite{Maeda2015}. Also, the deuteron is shown with the expected binding energy for the Minnesota potential. 
For $A=3$, two nuclei (\HeThree and \HThree) exist as well as the hypertriton. The $\{\Lambda nn\}$ state is not bound in this configuration. Reference~\cite{Maeda2015} predicts five supernuclei, three states with content $\{\Lambda_c^{+} pn\}$, one $\{\Lambda_c^{+} pp\}$ and $\{\Lambda_c^{+} nn\}$. The first three states are divided into $I=0$, which corresponds to a hypertriton-type configuration, with a deuteron core ($S=1$, $I=0$) and a "halo" $\Lambda_c^{+}$ around it. In reality, with the N-$\Lambda_c^+$ interaction chosen here, these states are more compact than even \HThree, but at lower binding energies a core-halo structure emerges. The $I=1$ state has a $\{pn\}_{S=0}^{I=1}$ core. In the isospin formalism, a $\{pn\}_{S=1}^{I=1}$ core cannot exist in an S-wave configuration due to the Pauli exclusion principle. $\{\Lambda_c^{+} pp\}$ and $\{\Lambda_c^{+} nn\}$ have $I=1$, $S=1/2$. Here, the core cannot form a deuteron by virtue of it being two equal nucleons. Thus they both can form two separate deuterons with the halo nucleus. In the case of $\{\Lambda_c^{+} pp\}$ the decay $\Lambda_c^+\rightarrow n+K^0_S+\pi^+$ is used. Here, no comprehensive measurements of the kinematics or polarization exist, so \texttt{ROOT::TGenPhaseSpace} is used. Due to the very similar structure and binding energy to the $\{\Lambda_c^{+} pp\}$ this will serve as a measure of the effect of the LHCb polarimetry measurement~\cite{LHCb:2023crj}.
\begin{figure}[!hbt]
    \centering
    \includegraphics[width=0.99\linewidth]{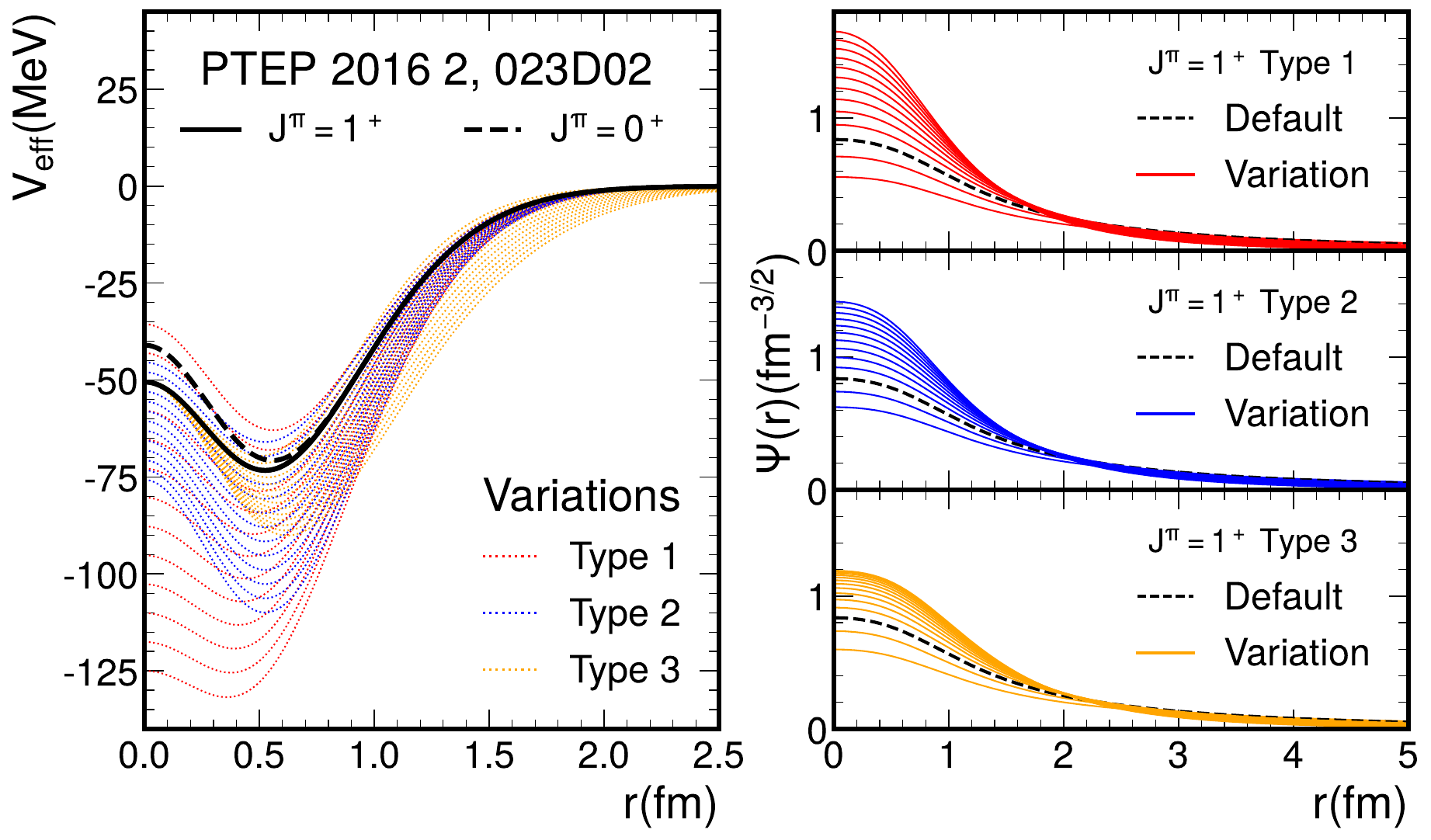}
    \caption{(left) Default potential from \cite{Maeda2015} for $J^\pi=0^+$ (dashed black) and $J^\pi=1^+$ (solid black). The variations of the $J^\pi=1^+$ potential used throughout this paper are shown as the colored dotted lines. Different types of variations are shown in different colors. (right) The $\{\Lambda_cn\}_{I=1/2}^{S=1}$ wave function resulting from the potential variations. The default is shown as the black dashed line.}
    \label{fig:PotentialVariations}
\end{figure}
Since the chosen N-$\Lambda_c^+$ is only one of many possibilities, the effect of changing the strength and range of the potential is studied. Figure~\ref{fig:PotentialVariations} (left) shows the default potential for $J^\pi=1^+$ and $J^\pi=0^+$ in black. The colored dotted lines show the variations tested for three different types of modifications on the central part of the potential:
\begin{enumerate}
    \item Modification of only $V_r^1$, which modifies the attractive well and leaves the repulsive quark model core unchanged
    \item Equal modification of $V_r^1$ and $V_r^2$ conserving the overall shape of the potential 
    \item Modifying only $\kappa_1$, changing the range of the attractive part of the potential
\end{enumerate}
Figure~\ref{fig:PotentialVariations} (right) shows the resulting wave functions from the default (black) and modified (colored) potential shapes for the $\{\Lambda_c^{+} n\}_{S=1}^{I=1/2}$. Clearly, only variations that result in a bound object are shown. The variations applied to the $A=2$ case are not the same as the $A=3$ case, since the latter is more tightly bound and a shallower potential still allows bound states to appear.
\section{Charmed nuclei branching fractions}
This section presents the results of the calculations described in Sec.~\ref{sec:BRCalc} using the potentials described in Sec.~\ref{sec:Potentials} for $A=2$ and $A=3$ (hyper/super)nuclei.
\subsection{A=2}
Due to Coulomb repulsion, the $\{\Lambda_c^+p\}$ states are much more shallowly bound (0.56 and 0.71 MeV, respectively), and the decay into $\Lambda_c^+\rightarrow p+\pi^++K^-$ does not result in a possible bound state. Furthermore, the decays into $\Lambda_c^+\rightarrow n+\pi^++K^0_S$ would require a further reconstruction of the $K^0_S\rightarrow\pi^+\pi^-$. A 4-body decay is experimentally significantly harder to access, due to a large background. Therefore, this section only considers the singly charged $\{\Lambda_c^+n\}$ states and the $\Lambda_c^+\rightarrow p+\pi^++K^-$ decay. All branching fractions are to be multiplied by the $\Lambda_c^+\rightarrow p+\pi^++K^-$ branching fraction, which in vacuum is about ($6.37\pm0.21$)\%~\cite{PDG2026}. It is unknown how this branching fraction changes inside nuclei, but a theoretical study of two-body branching fractions shows that the effect could be $\mathcal{O}(10\%)$~\cite{Ghosh:2016jjv}.
\begin{table}[!hbt]
    \centering
    \begin{tabular}{r||c|c}
        & $E_B$ (MeV) & $B(\rightarrow d+X)$ (\%) \\
    \hline\hline
       $d_{I=0}^{S=1}$ &  2.202 & ---\\\hline
       $\{\Lambda_c^+n\}_{I=1/2}^{S=0}$ &  1.363 & $(3.56\pm0.05)$ \%\\\hline
       $\{\Lambda_c^+n\}_{I=1/2}^{S=1}$ &   1.560 & $(3.05\pm0.06)$ \%\\
    \end{tabular}
    \caption{Overview of the branching ratios for the default potential~\cite{Maeda2015}}
    \label{tab:cDeuteronBranchingRatio}
\end{table}
Table~\ref{tab:cDeuteronBranchingRatio} presents the two supernuclear states as well as the deuteron as a reference. Their binding energies are calculated using an independent bound-state solver but agree with those published in Ref.~\cite{Maeda2015}. Their branching fractions for the default potential are $(3.05\pm0.06)$ for $J=1$ and $(3.56\pm0.05)$ for $J=0$. Despite being more tightly bound and already in the required $S=1$ state, the $ J=1$ state has a smaller branching fraction than the $J=0$ state. In the region of low proton momentum, which is the most relevant one for deuteron formation, the average spin transfer from the $\Lambda_c^+$ to the proton is negative. This favors deuteron formation in the $J=0$ case over the $J=1$ case.
\begin{figure}[!hbt]
    \centering
    \includegraphics[width=0.99\linewidth]{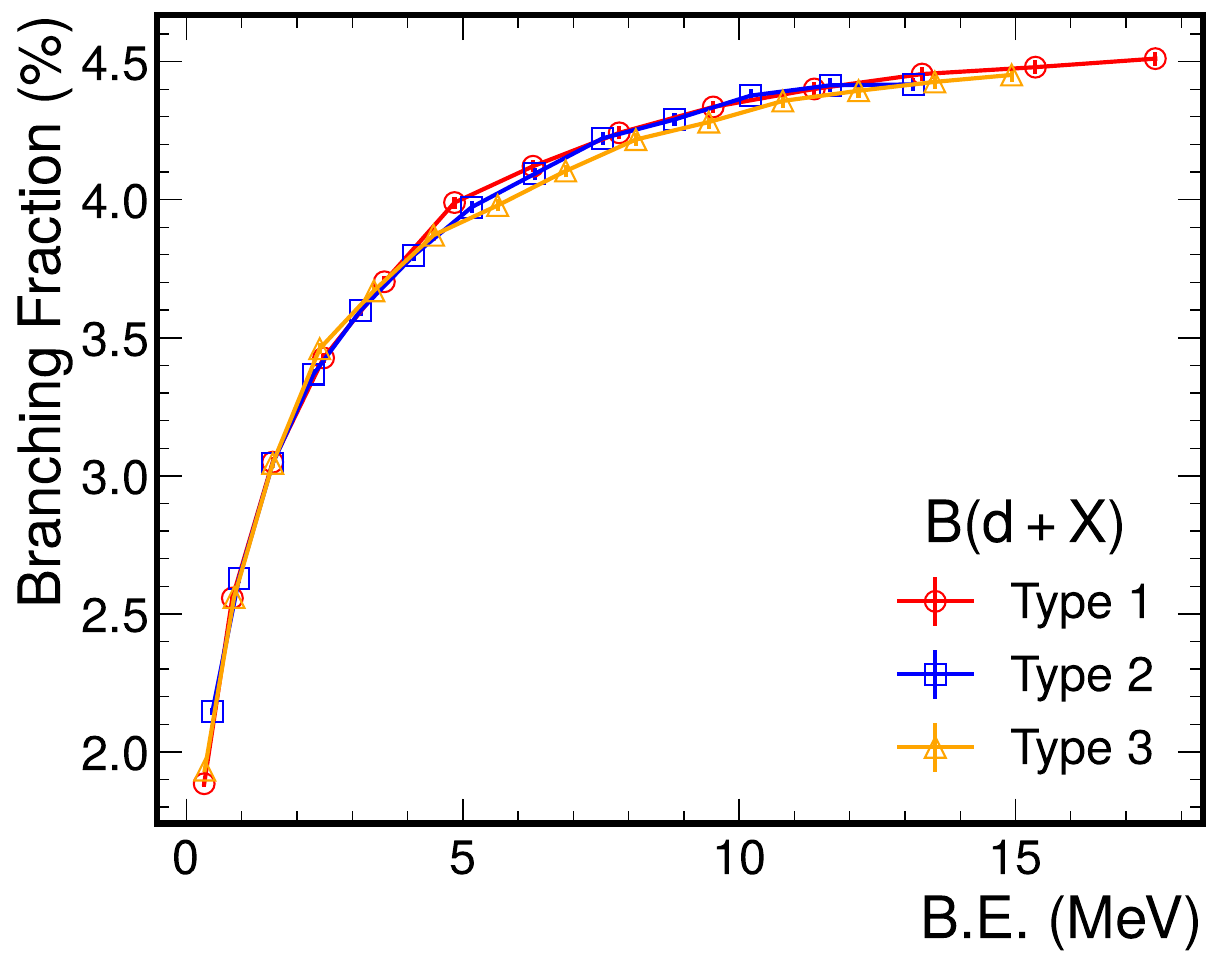}
    \caption{Branching fraction $\{\Lambda_c n\}_{I=1/2}^{S=1}\rightarrow d+X$ calculated as a function of binding energy. The binding energy changes by varying the interaction potential in 3 ways.}
    \label{fig:cDeuteronBR}
\end{figure}

The evolution of the branching fraction as a function of binding energy for the $\{\Lambda_c^+n\}_{I=1/2}^{S=1}$ state is shown in Fig.~\ref{fig:cDeuteronBR}. The first important observation is that the branching fraction only depends on the binding energy, regardless of the exact shape of the potential. The absence of this sensitivity suggests that the calculated branching fractions are universal once a measurement of the binding energy is available. Also, the branching fraction seems to level out to about $\approx4.5\%$ for large binding energies. Overall, the branching fraction for a bound state is expected to be between $1\%$ and $5\%$. Note that the lowest tested binding energy is only $B=0.320$ MeV. For $B\rightarrow0$ the expectation is $\mathcal{B}_0=0$ and extrapolating to $B=0$ using a function motivated by the expected $\mathcal{B}(B)\propto\sqrt{B}$ behavior
\begin{equation}
\label{eq:BRExtrapolation}
    \mathcal{B}(B)=\mathcal{B}_0+\frac{a\sqrt{B}}{1+b\sqrt{B}}
\end{equation}
gives the best fit parameters $a=4.8$, $b=0.78$ when fitted to the two lowest energy points.
\subsection{A=3}
\begin{figure}[!hbt]
    \centering
    \includegraphics[width=0.99\linewidth]{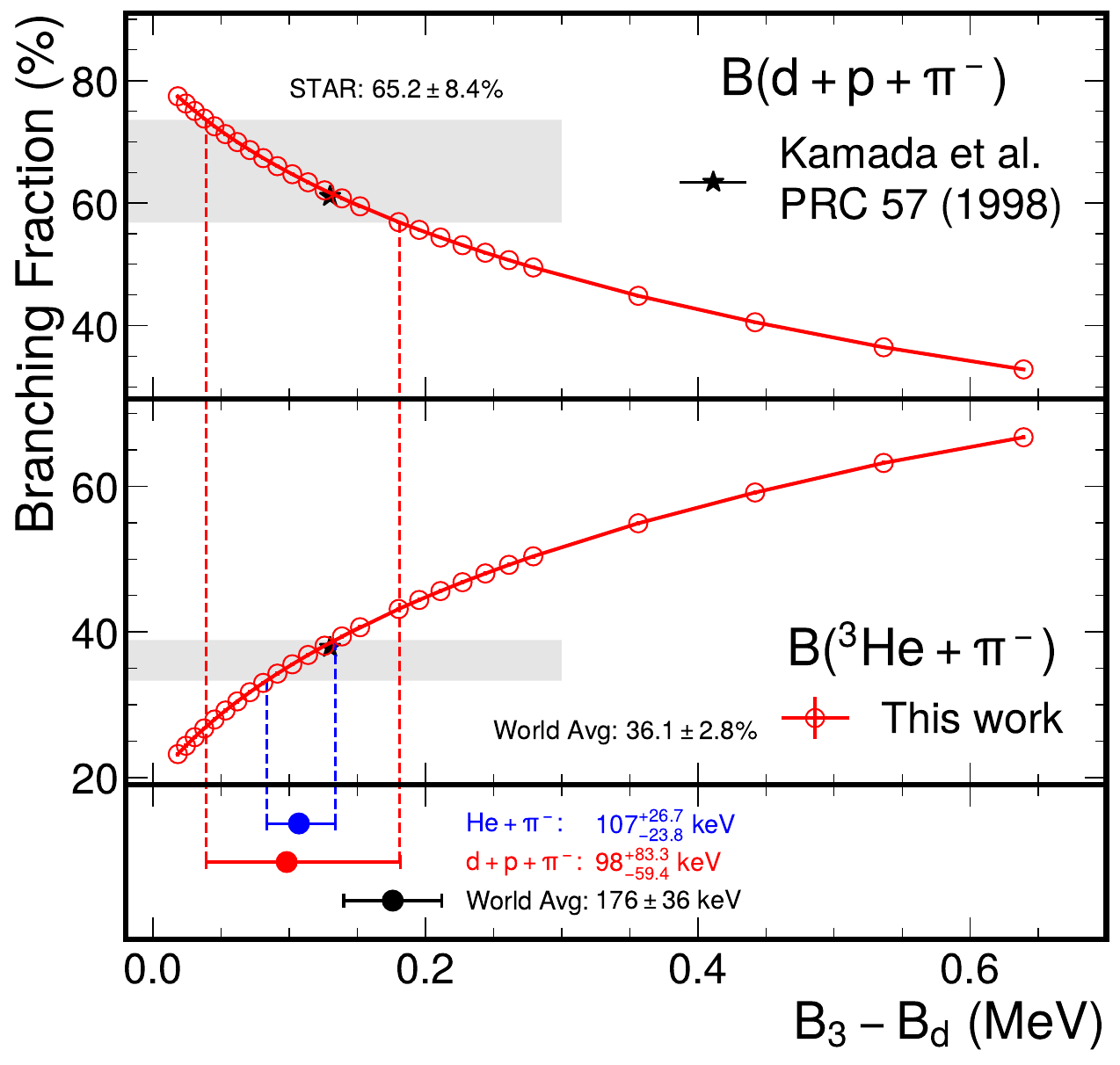}
    \caption{(upper\& middle) Branching fraction $\mathrm{^3_\Lambda H}_{S=1/2}^{I=0}\rightarrow d+p+\pi^-$ and $\mathrm{^3_\Lambda H}_{S=1/2}^{I=0}\rightarrow \mathrm{^3He}+\pi^-$ calculated as a function of binding energy by equally scaling $V_t$ and $V_s$ in Tab.~\ref{tab:PotentialParameters}. Indicated as the hatched bands are the STAR measurement~\cite{STAR:2026khp} for $d+p+\pi^-$ and the world average for $\HeThree+\pi^-$~\cite{AchenbachHypernuclides}. The inferred binding energy ranges that conform to these measurements are extended to the lower panel as dashed colored lines. (lower) World average binding energy obtained from only direct measurements compared to the inferred values from the measured branching fractions. All values are compatible with each other within less than two standard deviations. The $\HeThree+\pi^-$ decay hints at a slightly lower binding energy compared to the world average, while the $d+p+\pi^-$ decay is barely confining due to large experimental uncertainties.}
    \label{fig:HypertritonFraction}
\end{figure}

For the $A=3$ case, five supernuclei and the hypertriton are studied. Table~\ref{tab:A3BranchingRatios} shows the studied states with their calculated binding energies and the branching fractions into $(\rightarrow\HeThree+X)$ and $(\rightarrow d+p+X)$. As before, the binding energies are obtained from an independent calculation, but reproduce the values obtained in Ref.~\cite{Maeda2015}. The binding energies of \HeThree and \HThree are slightly higher than the experimental values ( 7.718 and 8.482, respectively). This is most likely due to the missing P-wave contribution in the present calculation. The anchor point for the method is hypertriton. Its branching fraction into $(\rightarrow\HeThree+\pi^-)$ has been measured to be $(36.1\pm2.8)\%$ relative to all $\pi^-$ final states~\cite{AchenbachHypernuclides}. This is the convention used in this work. Non-mesonic decays have not been observed to date and are not included in the normalization. Neither are 4-body mesonic decays, which contribute $<1\%$. In the current calculation, the 4-body mesonic decay $\mathcal{B}(\LhThree\rightarrow p+p+n+\pi^-)=(-0.05\pm0.42)\%$, compatible with 0 within statistical uncertainties. To find the total branching fraction, these numbers have to be multiplied by the $\Lambda\rightarrow p+\pi^-$ branching fraction, which in vacuum is $(64.1\pm0.5)\%$~\cite{PDG2026}, but finite density effects may change this value~\cite{Ghosh:2016jjv,Kamada:1997rv}. The 3-body decay $\LhThree\rightarrow d+p+\pi^-$ is hard to directly measure experimentally, but from recent STAR data~\cite{STAR:2026khp} one can infer $\mathcal{B}=(65.2\pm8.4)\%$. In Fig.~\ref{fig:HypertritonFraction}, the 2- and 3-body branching fractions for \LhThree, calculated as a function of the binding energy, can be seen\footnote{Using the Minnesota potential $B_\mathrm{d}=2.202$~MeV. The N-$\Lambda$ potential modifications are of Type 2.}. The upper panel shows $\mathcal{B}(\LhThree\rightarrow d+p+\pi^-)$, the middle panel $\mathcal{B}(\LhThree\rightarrow d+p+\pi^-)$. In both panels, the aforementioned experimental measurements are shown as gray-hatched bands. Also shown as the black stars are Fadeev equation benchmark calculations from Ref.~\cite{Kamada:1997rv} for a $\Lambda$ removal energy $B_\Lambda=0.13$~MeV. Overall, both calculations agree with each other at the given binding energy. The intersection points between the experimental branching fractions and the calculations are extended to the bottom panel, where the experimental binding energy is compared with the one inferred from the calculations. The experimental value is the world average~\cite{AchenbachHypernuclides} taking into account only direct measurements. The value for the 2-body decay shows a minor tension with the world average, but is compatible within 2 standard deviations.

\begin{table}[!hbt]
    \centering
    \begin{tabular}{r||c|c|c}
       & $E_B$ (MeV) & $\mathcal{B}(\rightarrow \mathrm{^3He}/\HThree+X)$& $\mathcal{B}(\rightarrow d+p+X)$ \\
    \hline\hline
       $\mathrm{^3He}_{S=1/2}^{I=1/2}$ & 7.92 & ---&---\\\hline
       $\mathrm{^3H}_{S=1/2}^{I=1/2}$ & 8.59 & --- & ---\\\hline
       $\mathrm{^3_\Lambda H}_{S=1/2}^{I=0}$ & 2.40 & $(43.2\pm0.3)$ \% & $(56.9\pm0.3)$ \%\\\hline
       $\{\Lambda_c^+ pn\}_{S=1/2}^{I=0}$ & 20.42 & $(2.43\pm0.09)$ \% & $(73.69\pm0.39)$ \%\\\hline
       $\{\Lambda_c^+ pn\}_{S=3/2}^{I=0}$ & 21.08 & $(9.18\pm0.16)$ \% & $(67.91\pm0.36)$ \%\\\hline
       $\{\Lambda_c^+ pn\}_{S=1/2}^{I=1}$ & 9.10 & $(6.00\pm0.014)$ \% & $(5.16\pm0.10)$ \%\\\hline
       $\{\Lambda_c^+ pp\}_{S=1/2}^{I=1}$ & 7.18 & $(6.06\pm0.16)$ \% & $(5.93\pm0.19)$ \%\\\hline
       $\{\Lambda_c^+ nn\}_{S=1/2}^{I=1}$ & 10.25 & $(12.465\pm0.09)$ \% & $(9.52\pm0.08)$ \%\\
    \end{tabular}
    \caption{Overview of the branching ratios for the default potential~\cite{Maeda2015}}
    \label{tab:A3BranchingRatios}
\end{table}
For the supernuclei, the $\{\Lambda_c^+ pn\}$ states with $I=0$ preferably decay into deuterons due to their $\{pn\}_{S=1}^{I=0}$ core, while the $I=1$ state decays mostly into $p+p+n+X$. The $\{\Lambda_c^+ pp\}_{S=1/2}^{I=1}$ and $\{\Lambda_c^+ pn\}_{S=1/2}^{I=1}$ mostly differ by how the decay is treated. For the former, the $\Lambda_c^+$ decays into a neutron, for which no detailed measurements exist, so a basic \texttt{TGenPhaseSpace} sampler is used. Their calculated branching fractions into $\HeThree+X$ are the same, while their isospin weights $w_I$ are different by a factor of two (Tab.~\ref{tab:IsospinWeights}). Furthermore, $\{\Lambda_c^+ nn\}_{S=1/2}^{I=1}$, which uses the full decay information from Ref.~\cite{LHCb:2023crj} but has a Triton final state, has roughly twice the branching fraction. Due to isospin symmetry, \HeThree and \HThree are very similar modulo Coulomb interaction, and their formation rate should be comparable. This suggests that the realistic treatment of decay kinematics is crucial when calculating branching fractions, with an effect of roughly a factor 2. The antipolarizing nature of the decay is also visible in the two $\{\Lambda_c^+ pn\}^{I=1}$, where the $S=3/2$ is much more likely to end up in the $\HeThree$ state with $S=1/2$ than the $S=1/2$ state. All branching fractions are to be multiplied by the $\Lambda_c^+\rightarrow p+\pi^++K^-$ or $\Lambda_c^+\rightarrow n+\pi^++K^0_S$ branching fractions, which in vacuum are $(6.37\pm0.21$)\% and $(1.86\pm0.09)\%$ respectively, but are expected to be modified due to finite density effects of the order of $\mathcal{O}(10\%)$~\cite{Ghosh:2016jjv}.

\begin{figure}[!hbt]
    \centering
    \includegraphics[width=0.99\linewidth]{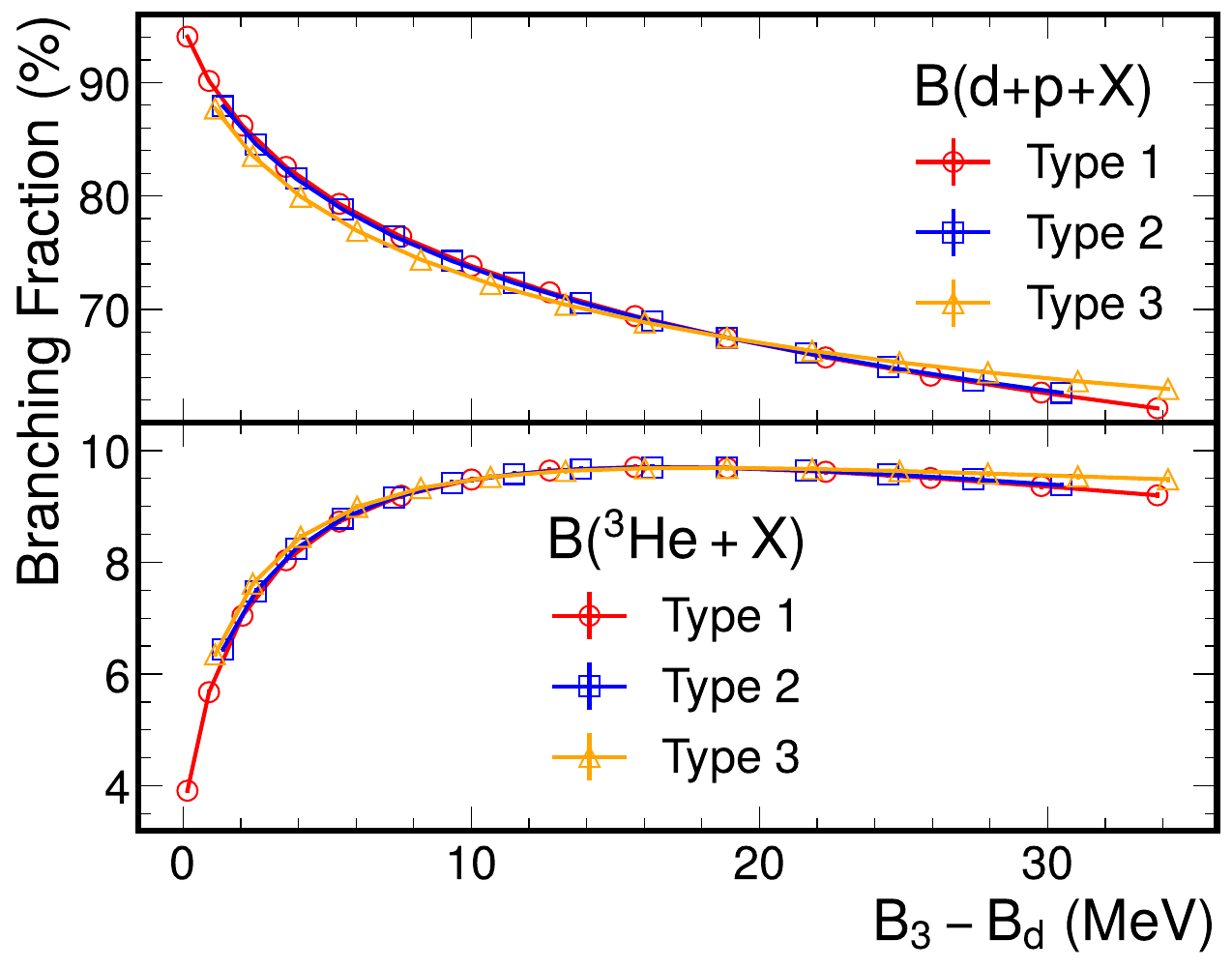}
    \caption{Branching fraction $\{\Lambda_c pn\}^{I=0}_{S=3/2}\rightarrow d+p+X$ and $\{\Lambda_c pn\}^{I=0}_{S=3/2}\rightarrow \mathrm{^3He}+X$ calculated as a function of binding energy. The binding energy changes by varying the interaction potential in 3 ways.}
    \label{fig:cHeliumBR}
\end{figure}

Figure ~\ref{fig:cHeliumBR} shows the evolution of the branching fraction of the deepest bound state $\{\Lambda_c^+ pn\}_{S=3/2}^{I=0}$ as a function of the binding energy. As in the charmed deuteron case the three different kinds of modifications result in the same branching fractions given the same binding energy. This inidcates the same kind of universal relation of the branching fraction to the binding energy. Overall the branching fraction to \HeThree drops with lower binding energy, while subsequently the decay into a deuteron grows. The growth of the deuteron fraction is much stronger than the drop of the \HeThree one, so this is not only an effect of more nucleons being available for deuteron formation. Extrapolating to $B_3-B_\mathrm{d}=0$ using Eq.~\ref{eq:BRExtrapolation} for the \HeThree final state gives $a=12.97$ and $b=2.37$. In this limit $\{\Lambda_c pn\}_{I=0}^{S=3/2}$ approaches the free $\Lambda_c^+$+d threshold, so the decay into d+p is expected to reach $\mathcal{B}_0=100\%$ and the extrapolation gives $a=-17.28$, $b=1.09$. For larger binding energies the \HeThree fraction seems to level out, even hints at a drop-off. However, studies into higher binding energies are physically likely irrelevant, since the potential used here already is a very optimistic calculations, and many potentials do not even predict an $A=3$ bound state at all~\cite{Garcilazo:2015qha,Haidenbauer:2017dua}.

\section{Summary}
This work calculates for the first time the branching fractions of $A=2$ and $A=3$ supernuclei into \HeThree and $d$ mesonic final states, enforcing the decay $\Lambda_c^+\rightarrow p+\pi^++K^-$ or $\Lambda_c^+\rightarrow n+\pi^++K^0_S$. For the former, the comprehensive measurement by LHCb~\cite{LHCb:2023crj} including a full polarization evaluation is used with the \texttt{Polarimetry} package~\cite{deBoer2026Polarimetry}. The latter is only used in the $\{\Lambda_c^+ pp\}_{S=1/2}^{I=1}$ case, since no $ppp$ or $pp$ bound state can exist. The calculation is performed in a Monte Carlo approach using bound state Wigner functions and it is benchmarked using the mesonic Hypertriton decays into \HeThree and d+p, which reproduces the latest measurements by STAR within two standard deviations. It was found that all five $A=3$ supernuclei decay into \HeThree or \HThree about 1-10\% and $A=2$ supernuclei about 1-5\% of the time under the condition that the $\Lambda_c^+$ decays into $p+K^-+\pi^+$. The vacuum branching fraction for this decay is an additional $(6.37\pm0.21)\%$, but finite density effects inside the nucleus could modify this value. The total branching fraction is therefore expected to be $\lesssim0.6\%$ for $A=3$ and $\lesssim0.3\%$ for $A=2$ supernuclei. The branching fractions into deuterons heavily depend on the structure of the $\{pn\}$ core. Furthermore interference effects could alter them. Lastly, the branching fractions are evaluated as a function of the binding energy by modifying the interaction potential~\cite{Maeda2015} in three distinct ways. It is found that the branching fraction depends only on the binding energy, not the exact shape of the potential, hinting at a universality of the results. Extrapolation of the branching fractions to zero binding energy are performed. In the future, this method can be used for $A=4$ and higher super and hyper nuclei as well as to exotic objects, such as molecular tetraquark candidates, to calculate different branching fractions, depending on the inner structure of these objects.
\section*{Acknowledgements}
The author thanks Alexander Kalweit, Andrea Rossi, and Marianna Mazzilli for their fruitful discussions and inspiration.
\section*{Declaration}
This work was supported by the Deutsche Forschungsgemeinschaft (DFG, German Research Foundation), project number 575942576 (Walter Benjamin Fellowship).
\appendix
\section{Discussion on p-d interference}
\label{App:Interference}
The potential interference between the $d_1$ and $d_2$ is estimated using the Cauchy-Schwarz inequality with their overlap in phase space, following a similar approach to Ref.~\cite{Garbarino:2003yq}. The coherent sum of two (complex) amplitudes $\sigma_1,\sigma_2$ is
\begin{equation}
    P=|\sigma_1+\sigma_2|^2=\underbrace{\sigma_1^2+\sigma_2^2}_{\equiv P_0} +2\mathrm{Re}(\sigma_1^*\sigma_2)\cos\phi,
\end{equation}
where $\phi$ is the phase angle between the two amplitudes. Since the observable $\mathcal{O}_i=\sigma_i^2\Rightarrow \sqrt{\mathcal{O}}=|\sigma_1|\Rightarrow |2\sigma_1\sigma_2|=2\sqrt{\mathcal{O}_1\mathcal{O}_2}$. The relative maximal interference $I_{max}$ is therefore
\begin{equation}
    \frac{P-P_0}{P_0}=I_{max}\cos\phi\Rightarrow I_{max}=\frac{2\sqrt{\mathcal{O}_1\mathcal{O}_2}}{\mathcal{O}_1+\mathcal{O}_2}.
\end{equation}
In reality, the amplitudes depend on multiple variables, such as momentum. In a binned amplitude distribution, they can be effectively seen as vectors
\begin{equation}
    \vec{\sigma_i}=(\sigma_{i1},\sigma_{i2},\dots)^T,
\end{equation}
so the observables become
\begin{equation}
    \mathcal{O}_i=\sum_j |\sigma_{ij}|^2,
\end{equation}
and the total coherent sum
\begin{equation}
    \label{eq:CoherentSum}
    P=\mathcal{O}_1+\mathcal{O}_2+ 2\mathrm{Re}\bigg(\underbrace{\sum_j|\sigma_{1j}||\sigma_{2j}|\exp(i\phi_j)}_{\equiv\, J}\bigg).
\end{equation}
The maximum interference amplitude can be found using Cauchy-Schwarz
\begin{equation}
    \label{eq:CauchySchwarz}
    |J|^2\leq ||\vec{\sigma_1}||^2||\vec{\sigma_2}||^2=\mathcal{O}_1\mathcal{O}_2.
\end{equation}
We can define $J$
\begin{equation}
    J=\kappa\exp(i\delta)\sqrt{\mathcal{O}_1\mathcal{O}_2},
\end{equation}
where $0<\kappa<1$ to ensure the inequality Eq.~\ref{eq:CauchySchwarz} and $\delta$ is the phase of the overlap. In general, $\kappa\exp(i\delta)=\frac{|\vec{\sigma_1}^\dagger\vec \sigma_2|}{||\vec{\sigma_1}||\ ||\vec \sigma_2||}$. With $\mathrm{Re}(J)=\kappa\sqrt{\mathcal{O}_1\mathcal{O}_2}\cos\delta$, we arrive at the same result as for the scalar case since here $\kappa=\frac{|\sigma_1^*\sigma_2|}{|\sigma_1||\sigma_2|}=1$ and
\begin{equation}
    I_{max}=\frac{\kappa\sqrt{\mathcal{O}_1\mathcal{O}_2}}{\mathcal{O}_1+\mathcal{O}_2}.
\end{equation}
Finally, we rewrite Eq.~\ref{eq:CoherentSum} to obtain the expression from Ref.~\cite{Garbarino:2003yq}
\begin{equation}
    P=(\sigma_1^2+\sigma_2^2)(1+I_{max}\cos\delta).
\end{equation}
Then we consider each bin $b$. Using the triangle inequality
\begin{equation}
    \label{eq:TriangleIneq}
    \bigg|\sum_bJ_b\bigg|\leq\sum_b|J_b|,
\end{equation}
and this property of each complex number $z=a+ib$
\begin{equation}
    \label{eq:ComplexAbsolute}
    |\mathrm{Re}z|=|a|\leq|z|=\sqrt{z^*z}=\sqrt{a^2+b^2},\ \forall a,b\in \mathbb{R}
\end{equation}
when summing over all bins $b$
\begin{multline}
    \frac{\bigg|\sum_b (P_b-P_{0b})\bigg|}{\sum_bP_{0b}}=\frac{2\bigg|\mathrm{Re}\big(\sum_b J_b\big)\bigg|}{\sum_bP_{0b}}\overset{(\ref{eq:ComplexAbsolute})}{\leq}\frac{2\bigg|\sum_b J_b\bigg|}{\sum_bP_{0b}}\\\overset{(\ref{eq:TriangleIneq})}{\leq}\frac{2\sum_b \big|J_b\big|}{\sum_bP_{0b}}\overset{(\ref{eq:CauchySchwarz})}{\leq}\frac{2\sum_b \sqrt{\mathcal{O}_{1b}\mathcal{O}_{2b}}}{\sum_bP_{0b}}\\
=\frac{\sum_b P_{0b}I_{\max,b}}{\sum_b P_{0b}}
\equiv I_{\mathrm{bin}}.
\label{eq:IBin}
\end{multline}
In this work, $\mathcal{O}_1=d_1+p$ and $\mathcal{O}_2=d_2+p$ are the p-d pair yield distributions. The yields were tabulated in bins of $\vec P=\vec P_d$, $\vec k=\vec p_p$ and $\cos\theta=\frac{\vec{P}\cdot\vec k}{|\vec P|\ |\vec k|}$ and summed over all bins $b$ using Eq.~\ref{eq:IBin}.
The obtained values for $I_{bin}$ are shown in Tab.~\ref{tab:Coherence}. To put them into perspective: The \LhThree decay rate calculated in Ref.~\cite{Schaefer2022} changes by 3.5\% when turning off the proton exchange. So the real effect is expected to be less than shown here. Also, the strength depends on the binding energy, since it is directly dependent on the relative strength of the two deuteron channels. A detailed study of this effect is relegated to future work. $\{\Lambda_c^+ pn\}_{S=1/2}^{I=1}$ has no interference, since $d_1=0$. $\{\Lambda_c^+ pp\}_{S=1/2}^{I=1}$ and $\{\Lambda_c^+ nn\}_{S=1/2}^{I=1}$ have 100\% interference, since the two possibilities for deuteron formation are exactly equal. 
\begin{table}[!hbt]
    \centering
    \begin{tabular}{c||c|c|c}
        Nucleus&$\mathrm{^3_\Lambda H}_{S=1/2}^{I=0}$ & $\{\Lambda_c^+ pn\}_{S=1/2}^{I=0}$ & $\{\Lambda_c^+ pn\}_{S=3/2}^{I=0}$ \\\hline
         $I_{bin}$& 21.2\% & 22.4\% &20.3\%  \\
         \hline\hline
         Nucleus&$\{\Lambda_c^+ pn\}_{S=1/2}^{I=1}$ & $\{\Lambda_c^+ pp\}_{S=1/2}^{I=1}$ & $\{\Lambda_c^+ nn\}_{S=1/2}^{I=1}$\\\hline
         $I_{bin}$& 0.0\% & 100\% & 100\%\\
    \end{tabular}
    \caption{Values of the maximum fully coherent interference strength in the $p+d+X$ final state channels.}
    \label{tab:Coherence}
\end{table}

\bibliography{Bibliography}

\end{document}